\documentclass[conference,letterpaper]{IEEEtran}
\IEEEoverridecommandlockouts

\usepackage[T1]{fontenc}
\usepackage[utf8]{inputenc}
\usepackage{amsmath,amssymb}
\usepackage{graphicx}
\usepackage{cite}
\usepackage{url}
\usepackage{booktabs}

\renewcommand{\footnoterule}{\kern-3pt\hrule width 75bp height 0.4bp\kern2.6pt}

\begin{document}

\title{V-PVA: Task-Aligned Vascular Conditioning for Vessel-Specific Intracranial Aneurysm Segmentation}

\author{\IEEEauthorblockN{Yunho Choe$^{1}$, Youngung Han$^{1}$, Suyeon Park$^{2}$, Kyeonghun Kim$^{3}$\\
Jinoh Jeong$^{1}$, Dohyun Kweon$^{4}$, Yului Jeong$^{1}$\\
Hyunsu Go$^{1}$, Ken Ying-Kai Liao$^{5}$, Pa Hong$^{6}$, Hyuk-Jae Lee$^{1}$, Nam-Joon Kim$^{1\dagger}$}
\IEEEauthorblockA{$^{1}$Seoul National University, Seoul, Republic of Korea\\
$^{2}$College of Pharmacy, Duksung Women's University, Seoul, Republic of Korea\\
$^{3}$OUTTA, Seoul, Republic of Korea\\
$^{4}$Kyung Hee University, Seoul, Republic of Korea\\
$^{5}$NVIDIA, Taiwan\\
$^{6}$Department of Radiology, Samsung Changwon Hospital, Sungkyunkwan University School of Medicine}
\thanks{$^{\dagger}$Corresponding author: Nam-Joon Kim. \copyright\ 2027 IEEE. Personal use of this material is permitted. Permission from IEEE must be obtained for all other uses, in any current or future media, including reprinting/republishing this material for advertising or promotional purposes, creating new collective works, for resale or redistribution to servers or lists, or reuse of any copyrighted component of this work in other works.}}

\maketitle

\begin{abstract}
Intracranial aneurysms are focal dilations of cerebral arteries whose rupture can cause subarachnoid hemorrhage. Clinical evaluation considers aneurysm size, morphology, and arterial location when assessing rupture risk and treatment options. Intracranial aneurysm analysis therefore requires both lesion delineation and anatomical localization. Direct vessel-specific segmentation predicts lesion extent and anatomical identity in one dense output, although lesion search, candidate rejection, and location assignment draw on different vascular evidence. To make these decisions explicit, we propose V-PVA (Vessel-guided Proposal, Verification, and Assignment), which uses predicted vessel information for class-agnostic proposal, component-level verification, and anatomical assignment while preserving accepted proposal boundaries. On an internal TopAneu-26 split of 334 training, 41 validation, and 41 held-out CTA/MRA cases, V-PVA achieved held-out vessel-specific mask Dice of 0.1401 and class-presence F1 of 0.2994, substantially exceeding both scores of the five tested comparison systems. In a validation-only gate ablation, component verification increased Dice from 0.1900 to 0.2601 and F1 from 0.3580 to 0.4330. In a separate validation proposal comparison, adding a predicted binary vessel map increased all-case proposal-mask Dice from 0.6119 to 0.7032. Component-level analysis distinguished proposal misses, verification losses, and incorrect location assignments. These findings support matching the form of predicted vascular information to each decision when producing vessel-specific aneurysm masks.
\end{abstract}


\section{Introduction}

Small intracranial aneurysms can be difficult to detect in CTA, while normal arterial bifurcations and infundibula can resemble lesions~\cite{wei2024,kim2026anatomy}. Finding a lesion is only part of intracranial aneurysm assessment; its morphology and arterial location also matter~\cite{etminan2022,thompson2015}. Automated CTA/MRA analysis should therefore delineate lesion extent and identify its vessel-specific location: a binary mask does not encode location, whereas a location label alone does not describe lesion extent. In a healthcare image-review system, the resulting boundary and vessel-specific label could be displayed together on the source scan for clinician confirmation.

Vessel anatomy can inform three related decisions: where to propose a lesion, whether a candidate is an aneurysm, and which vessel-specific location it occupies. Vessel support and proximity can guide candidate generation, but proximity alone cannot establish that a candidate is an aneurysm. Candidate shape and surrounding image and vascular context inform verification, while semantic vessel identity provides additional evidence for fine-grained location assignment. Localized detail and multiscale context have also been used for boundary-sensitive prediction in 3D MRI~\cite{han2026losa,han2026neonet}. Because vessel identities and aneurysm-location labels follow different taxonomies, a predicted vessel label should inform rather than directly determine the lesion label~\cite{topaneu2026,damutten2026}. At bifurcations or where small predicted vessel branches are missing, a hard mapping from vessel identity to aneurysm location could exclude the correct label. These three decisions motivate using vascular information according to the purpose of each stage.

Separating lesion proposal from location assignment allows candidate generation to pool lesions across location classes, while assigning fine-grained identity once per component. We propose \emph{V-PVA}, a sequential proposal--verification--assignment framework for vessel-specific aneurysm segmentation. A vessel parser is trained separately and then frozen; at inference, its predictions yield vessel support, proximity, and semantic maps. A class-agnostic network proposes lesion regions, a two-scale verifier accepts or rejects each connected candidate component, and an independent assigner labels accepted components. Verification makes a decision for each component rather than re-segmenting its voxels, so an accepted component retains the proposal mask during labeled reconstruction. The central contribution is this task-aligned use of vascular information across distinct decisions within a component-level, mask-preserving framework.

TopAneu-26 is suited to studying this design because its CTA/MRA data provide voxel-level aneurysm masks and fine-grained vessel-specific location labels, many of which are sparsely represented~\cite{topaneu2026,damutten2026}. We evaluate the system on an internal split of 334 training, 41 validation, and 41 held-out cases using the released vessel-specific segmentation evaluator~\cite{topaneu2026}. Comparisons include direct 52-location segmentation models based on 3D U-Net~\cite{cicek2016}, SegResNet~\cite{myronenko2019}, SwinUNETR~\cite{swinunetr2022}, and UNETR~\cite{unetr2022}, as well as a same-split reimplementation of Tapar's vessel-aware multi-task 3D U-Net~\cite{taparsah2026}.

\section{Method}

\subsection{Anatomical Representations}

\begin{figure*}[t]
\centering
\includegraphics[width=\textwidth]{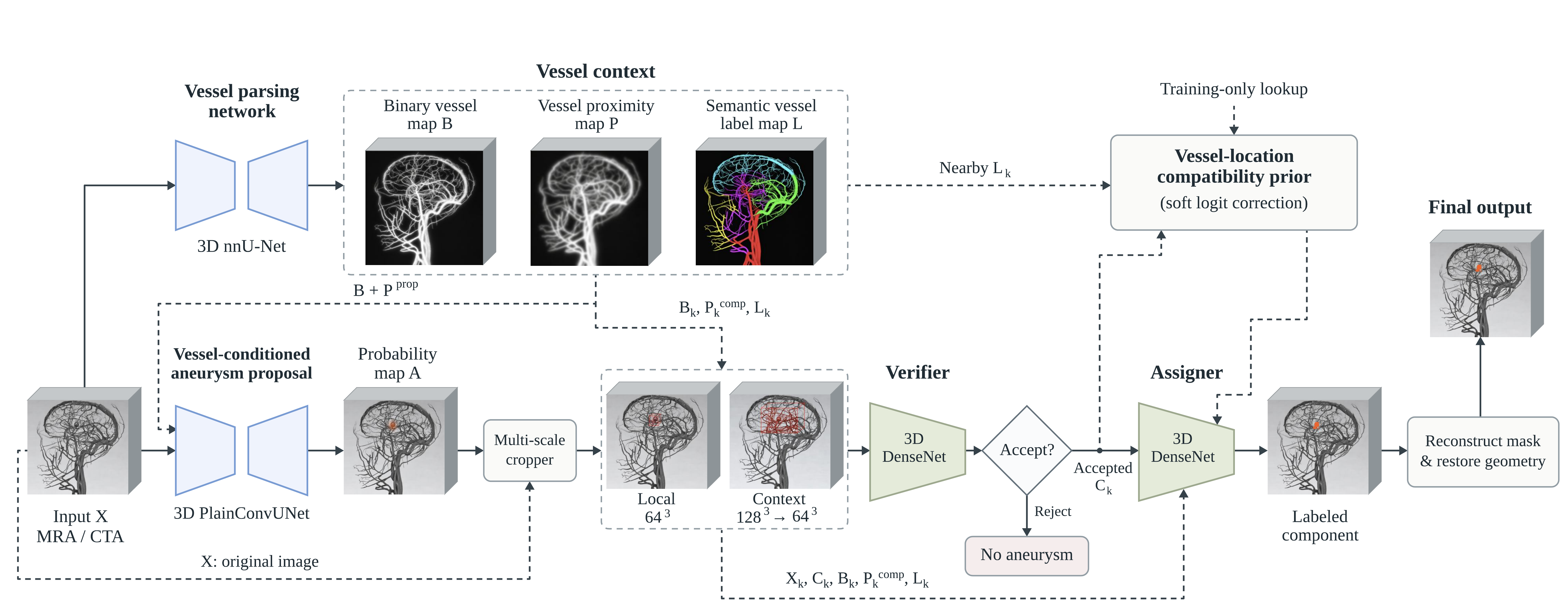}
\caption{V-PVA inference pipeline. Predicted vessel information supports lesion proposal, component verification, and anatomical assignment; rejected components become background, while accepted components retain their proposal voxels during labeled reconstruction.}
\label{fig:architecture}
\end{figure*}

Let $X$ denote a 3D CTA or MRA image and $\hat{Y}(\mathbf{x})\in\{0,1,\ldots,52\}$ the predicted aneurysm mask, with zero reserved for background. The inference flow is shown in Fig.~\ref{fig:architecture}.
A separately trained full-resolution 3D nnU-Net~\cite{isensee2021} vessel parser predicts $S\in\{0,\ldots,36\}$, comprising background and 36 vessel classes, and is frozen before aneurysm inference. From $S$, we derive three parallel anatomical representations: a binary vessel map $B$, a vessel proximity map $P$, and a semantic vessel-label map $L$. The binary and semantic maps are $B(\mathbf{x})=\mathbf{1}[S(\mathbf{x})>0]$ and $L(\mathbf{x})=S(\mathbf{x})$. Let $d(\mathbf{x},B)$ be the Euclidean distance, in voxels, from $\mathbf{x}$ to the foreground of $B$ on the working grid. Proposal uses a fixed distance-binned encoding, whereas component stages compute a smoother encoding from $B$ within each crop:
\begin{equation}
\begin{aligned}
P^{\mathrm{prop}}(\mathbf{x})&=g_{\mathrm{prop}}\!\left(d(\mathbf{x},B)\right),\\
P^{\mathrm{comp}}(\mathbf{x})&=\exp\!\left[-d(\mathbf{x},B)/8\right].
\end{aligned}
\label{eq:proximity}
\end{equation}
$B$ indicates predicted vessel tissue; $P$ retains graded evidence around that tissue instead of hard-excluding voxels outside $B$; and $L$ retains categorical vessel identity for contextual embedding rather than direct conversion into a lesion-location label. At final inference, all three representations come from the frozen parser's predictions on $X$, not reference vessel annotations.

\subsection{Binary Proposal}

The binary proposal stage receives normalized $X$, $B$, and $P^{\mathrm{prop}}$ and outputs an aneurysm-foreground probability map $A$. Its network is a six-level 3D PlainConvUNet with encoder widths $(32,64,128,256,320,320)$, a skip-connected decoder, and a two-class segmentation output. This class-agnostic prediction captures lesion candidates without simultaneously resolving 52 anatomical locations. $X$ provides lesion appearance, while $B$ and $P^{\mathrm{prop}}$ provide vessel support and proximity without hard-masking tissue outside predicted vessels. We form the candidate mask $M_A(\mathbf{x})=\mathbf{1}[A(\mathbf{x})>0.5]$ and partition it into components $\mathcal{C}=\{C_k\}_{k=1}^{K}$ using 26-connectivity: voxels touching at a face, edge, or corner are connected. Each component is a downstream candidate and need not correspond one-to-one to an annotated lesion. Spatially separate proposals are then verified and labeled independently rather than sharing one image-level decision.

\subsection{Component Verification}

For each $C_k$, the verification stage crops $X$, $C_k$, $B$, and $L$ at two spatial scales, computes $P^{\mathrm{comp}}$ from each cropped $B$, and outputs an aneurysm score $s_k$. A $64^3$ local crop is centered on $C_k$; a $128^3$ context crop is reduced to $64^3$. At each scale, cropped $X$, $C_k$, $B$, and $P^{\mathrm{comp}}$ form four dense channels, and an eight-channel learned embedding represents cropped $L$. Here $C_k$ identifies the candidate, $B$ and $P^{\mathrm{comp}}$ describe its relation to predicted vessel tissue, and $L$ identifies surrounding vessels. When crops are resized, $X$ and $P^{\mathrm{comp}}$ use continuous interpolation, whereas $C_k$, $B$, and $L$ use nearest-neighbor interpolation.

Separate local and context 3D DenseNet~\cite{huang2017} encoders each have four dense blocks of $(5,6,6,4)$ layers with growth rates $(16,20,24,24)$, group normalization, and SiLU activations. Global and component-masked pooling yield 448 features per scale and an 896-dimensional representation after concatenation. A $896\rightarrow256\rightarrow2$ classifier with dropout 0.3 converts it to $s_k$. If $s_k<\tau_V$, the component is rejected as background; otherwise, it proceeds to anatomical assignment. The acceptance threshold $\tau_V$ is fixed on validation data.

\subsection{Anatomical Assignment and Reconstruction}

For each accepted $C_k$, the anatomical assignment stage receives the same types of two-scale inputs---$X$, $C_k$, $B$, $P^{\mathrm{comp}}$, and $L$---and outputs 52 aneurysm-location logits $z_{k,\ell}$. It uses its own two-scale DenseNet classifier with a $896\rightarrow256\rightarrow52$ output structure. Because the 36 vessel identities and 52 aneurysm locations follow different taxonomies, location is inferred from lesion appearance and vessel context rather than copied from the nearest vessel label~\cite{topaneu2026,damutten2026}.

A hard vessel-to-location rule could remove the correct class when a lesion contacts several arterial segments, a small branch is absent from the parser output, or a location is rare in training data. We therefore supplement the learned logits with a finite penalty for locations unsupported by nearby vessel evidence, rather than forbidding those locations. To determine which locations receive a penalty, we construct vessel--location co-occurrence counts from positive proposal components, lesion-location labels, and frozen-parser vessel predictions on the \emph{training split only}. These counts define an inference-time compatibility set; they do not alter the assigner's network weights. For an accepted $C_k$, we inspect nonbackground vessel labels inside the component and in regions expanded by four and eight iterations of 3D six-neighbor dilation. These expansions seek nearby parent-vessel evidence when the component contains few predicted vessel voxels; they do not enlarge its reconstruction mask. We retain up to three frequent vessel labels per region. For each selected vessel identity, location labels are retained in training-frequency order to cover 95\% of its observations where possible, with at least three labels if available and at most ten. Their union is $\mathcal{A}_k=\mathcal{A}(C_k,L)$, and the assigner logits are modified as follows:
\begin{equation}
\begin{aligned}
\tilde{z}_{k,\ell}&=z_{k,\ell}-\lambda\mathbf{1}[\mathcal{A}_k\ne\varnothing]\mathbf{1}[\ell\notin\mathcal{A}_k],\\
\hat{\ell}_k&=\arg\max_{\ell}\tilde{z}_{k,\ell}.
\end{aligned}
\label{eq:prior}
\end{equation}
If $\mathcal{A}_k$ is empty, no penalty applies; otherwise sufficiently strong image evidence can still select a location outside the set. The compatibility strength $\lambda=2$ was fixed using validation data before held-out scoring.

Let $\mathcal{C}_{\mathrm{acc}}=\{C_k\in\mathcal{C}:s_k\geq\tau_V\}$ denote accepted components. Reconstruction assigns each component's predicted location to its existing voxels:
\begin{equation}
\hat{Y}(\mathbf{x})=\sum_{C_k\in\mathcal{C}_{\mathrm{acc}}}
\hat{\ell}_k\,\mathbf{1}[\mathbf{x}\in C_k].
\label{eq:reconstruct}
\end{equation}
Verification removes rejected components, whereas assignment labels accepted components without re-segmenting their boundaries. Nearest-neighbor resampling returns the categorical mask to the source image's shape and geometry.

\subsection{Training and Evaluation Protocol}

\noindent\emph{Vessel parser.} Compatible weights from the released TOF-MRI aneurysm model initialize the 3D nnU-Net, while its segmentation output is configured for 37 classes~\cite{indrakanti2026}. The parser is trained for 1000 epochs with Dice--cross-entropy against dataset-provided, organizer-model-generated silver vessel masks, without left--right mirroring, and its final-epoch checkpoint is frozen after validation audit~\cite{topbrainvesseldocker2026}. Parser foreground Dice denotes the validation-case mean overlap between predicted and silver-reference binary nonbackground vessel regions; it does not measure vessel-class identity accuracy.

\noindent\emph{Binary proposal.} The proposal network uses dataset-provided vessel context during training and is optimized for 1000 epochs with deep-supervised Dice--cross-entropy on $128\times160\times112$ voxel patches, batch size two, and Nesterov SGD (initial learning rate $10^{-2}$, momentum 0.99, weight decay $3\times10^{-5}$, and polynomial learning-rate decay). The fixed $P^{\mathrm{prop}}$ distance bins are $\{0\}$, $(0,1]$, $(1,2]$, $(2,4]$, $(4,8]$, $(8,16]$, $(16,32]$, and $(32,\infty)$ voxels, assigned input values $8.0,4.6,3.0,2.3,2.0,1.7,0.7,0.25$, respectively; these are neither loss weights nor hard exclusions.

\noindent\emph{Verification.} The verifier trains on in-sample proposal components; a component is positive if it overlaps a ground-truth lesion. Its two-class classifier minimizes cross-entropy for 80 epochs using AdamW (learning rate and weight decay $10^{-4}$), cosine scheduling, and batch size two. Implemented class-weight clipping gives both classes equal weights, making the loss effectively unweighted. Validation component F1 selects the checkpoint and fixes the acceptance threshold at $\tau_V=0.07$.

\noindent\emph{Assignment.} The assigner trains on ground-truth lesion components for 120 epochs with AdamW (learning rate and weight decay $10^{-4}$), cosine scheduling, batch size two, and class-weighted cross-entropy. When a training component overlaps multiple ground-truth location labels, its target is the majority nonbackground label among the overlapping voxels. For class $c$ with $n_c$ training examples, the weight is $w_c=\operatorname{clip}((n_c+1)^{-1/2},0.25,8)$. Validation fixed-class macro-F1 selects the checkpoint; the vessel--location lookup is estimated separately from training data and does not alter network weights. Proposal, verifier, and assigner use dataset-provided vessel context during training, whereas final inference uses frozen-parser predictions; these checkpoints underwent no prediction-aware retraining.

\noindent\emph{Comparators.} Image-only 3D U-Net, SegResNet, SwinUNETR, and UNETR each predict background plus 52 locations on the same split and cache. They train for 150 epochs from random initialization on $64\times96\times96$ voxel patches. During training, ground-truth-positive cases are sampled with probability 0.7 to expose sparse lesions; class-weighted voxel cross-entropy, binary-lesion soft Dice, and present-location soft Dice form the loss. AdamW with cosine scheduling is used, and validation-patch exact-label foreground Dice selects checkpoints. A same-split reimplementation of Tapar's vessel-aware multi-task 3D U-Net~\cite{taparsah2026} takes $X$ and frozen predicted $L$ as input and produces segmentation and location-presence outputs; validation data select its checkpoint and fix a location-presence threshold of 0.15 and a minimum component volume of $10\,\mathrm{mm}^3$. Its original five-fold ensemble and preprocessing are not reproduced. Taken together, these comparisons do not isolate the effect of staging under matched compute: the direct models use shorter training schedules and smaller patches than the proposal network, while V-PVA also trains a vessel parser and two component classifiers.

\noindent\emph{Evaluation.} All experiments use the same 334/41/41 training/validation/held-out case split and a common 0.6-mm working grid. Fixed models are assessed with the released vessel-specific segmentation evaluator~\cite{topaneu2026}. P, R, F1, and MCC measure case-wise location-class presence, whereas Dice, HD95, and VOLSIM assess vessel-specific labeled masks. Undefined location classes are excluded separately for each macro metric, so its denominator can differ between systems. Held-out cases do not select a model, checkpoint, threshold, or compatibility strength.

\section{Results}

\subsection{Held-Out Main Comparison}

\begin{table*}[t]
\caption{Held-out vessel-specific segmentation (41 cases).}
\label{tab:main-results}
\centering
\normalsize
\setlength{\tabcolsep}{3pt}
\begin{tabular}{lccccccc}
\toprule
Method & P & R & F1 & MCC & Dice & HD95 (mm) & VOLSIM \\
\midrule
3D U-Net~\cite{cicek2016} & 0.0494 & \textbf{0.5500} & 0.0573 & 0.1188 & 0.0025 & 282.71 & 0.0139 \\
SegResNet~\cite{myronenko2019} & 0.0425 & 0.2667 & 0.0255 & 0.0072 & 0.0007 & 287.03 & 0.0040 \\
SwinUNETR~\cite{swinunetr2022} & 0.0580 & 0.2500 & 0.0452 & 0.0586 & 0.0044 & 283.93 & 0.0102 \\
UNETR~\cite{unetr2022} & 0.0482 & 0.2267 & 0.0284 & 0.0219 & 0.0014 & 286.48 & 0.0048 \\
VesselAware-MTNet~\cite{taparsah2026} & 0.1996 & 0.2600 & 0.1438 & 0.2689 & 0.0416 & 259.83 & 0.0563 \\
\textbf{V-PVA} & \textbf{0.4058} & 0.3833 & \textbf{0.2994} & \textbf{0.4474} & \textbf{0.1401} & \textbf{223.04} & \textbf{0.1571} \\
\bottomrule
\end{tabular}
\end{table*}

Table~\ref{tab:main-results} reports the 41-case held-out comparison. Its VesselAware-MTNet row is our same-split reimplementation, not the original challenge submission. V-PVA achieved Dice 0.1401 and F1 0.2994, versus 0.0416 and 0.1438 for VesselAware-MTNet; the four direct 52-location models obtained Dice 0.0007--0.0044 and F1 0.0255--0.0573. V-PVA also had the highest precision, MCC, and VOLSIM and the lowest HD95 among the tested systems. Although 3D U-Net had higher class-presence recall (0.5500 versus 0.3833), its precision of 0.0494 and Dice of 0.0025 show that this did not translate into accurate vessel-specific masks. Across the 25 ground-truth-positive location classes shared by all systems, mean Dice was 0.1513 for V-PVA, 0.0483 for VesselAware-MTNet, and 0.0007--0.0044 for the direct models. For the 0.1030 V-PVA--VesselAware-MTNet Dice difference on these 25 classes, a post hoc case-level paired bootstrap yielded a 95\% percentile interval of 0.0455--0.2144.

\subsection{Pipeline Error Analysis}

We audited the assembled pipeline on validation data to identify where annotated lesions were lost or mislabeled. Of 39 lesions assessed using resampled cached labels, nine were missed at proposal, three were removed by verification, seven survived but received an incorrect location, and 20 received the exact location. Thus, 20 of 27 lesions surviving proposal and verification were assigned correctly. These stagewise counts describe lesion-level errors and are separate from the source-space evaluator scores in Table~\ref{tab:main-results}.

\subsection{Ablation Studies}

We first assessed the verification gate with fixed proposal components and assigner, then compared proposal inputs and two verifier configurations on validation data.

\begin{table*}[t]
\caption{Verification-gate ablation on validation data (41 cases).}
\label{tab:stagewise}
\centering
\normalsize
\setlength{\tabcolsep}{7pt}
\begin{tabular}{lccccccc}
\toprule
Setting & P & R & F1 & MCC & Dice & HD95 (mm) & VOLSIM \\
\midrule
Verifier off & 0.3140 & \textbf{0.6300} & 0.3580 & 0.4550 & 0.1900 & 210.65 & 0.2135 \\
Verifier on & \textbf{0.4583} & 0.5600 & \textbf{0.4330} & \textbf{0.5268} & \textbf{0.2601} & \textbf{180.97} & \textbf{0.2926} \\
\bottomrule
\end{tabular}
\end{table*}

With the same 94 proposal components and fixed assigner, enabling verification retained 44 components and raised Dice from 0.1900 to 0.2601, F1 from 0.3580 to 0.4330, and precision from 0.3140 to 0.4583; recall decreased from 0.6300 to 0.5600 (Table~\ref{tab:stagewise}). On the 28 location classes defined under both gate settings, Dice was 0.2601 with verification and 0.1968 without it. The gate removed 47 of 63 candidates without lesion overlap and three of 31 with overlap, increasing component precision from 0.3298 to 0.6364. Because accepted components retain their original boundaries, this gain reflects candidate filtering rather than voxel-level re-segmentation.

Next, independently trained image-only and image-plus-predicted-binary-vessel proposal variants used the same split, trainer, and schedule; neither received $P^{\mathrm{prop}}$ (Table~\ref{tab:proposal-ablation}). Adding $B$ increased mean all-case proposal Dice from 0.6119 to 0.7032 and component precision from 0.4324 to 0.4921, while reducing false positives per case from 1.0244 to 0.7805. Mean Dice on the 30 lesion-positive cases also increased from 0.5696 to 0.6277. Both variants overlapped 31 of 37 lesions, so lesion recall was unchanged. Among 11 lesion-empty cases, eight image-only and ten image-plus-vessel predictions were correctly empty; empty prediction/reference pairs receive Dice 1 and contribute to the all-case mean. The full proposal also uses $P^{\mathrm{prop}}$ and a different training-anatomy protocol and is therefore not a matched third variant.

\begin{table}[t]
\caption{Proposal inputs on validation data.}
\label{tab:proposal-ablation}
\centering
\normalsize
\setlength{\tabcolsep}{3pt}
\begin{tabular}{lcccc}
\toprule
Input & Dice & Recall & Comp. P & FP/case \\
\midrule
Image & 0.6119 & 0.8378 & 0.4324 & 1.0244 \\
Image + vessel & \textbf{0.7032} & 0.8378 & \textbf{0.4921} & \textbf{0.7805} \\
\bottomrule
\end{tabular}
\end{table}

Finally, two independently trained verifier variants were compared at matched component recall of 28/31 (Table~\ref{tab:verifier-ablation}). The local/context variant without vessel inputs attained AUPRC 0.8460 and precision 0.7778, versus 0.7646 and 0.7368 for the local-only variant with vessel inputs. These implemented configurations also differ in spatial context and model capacity, so the comparison does not isolate the contribution of vessel cues.

\begin{table}[t]
\caption{Verifier configurations with differing vessel inputs on validation data.}
\label{tab:verifier-ablation}
\centering
\normalsize
\setlength{\tabcolsep}{3pt}
\begin{tabular}{lccc}
\toprule
Input & AUPRC & Precision & FP/case \\
\midrule
Local & 0.7646 & 0.7368 & 0.2439 \\
Local/context & \textbf{0.8460} & \textbf{0.7778} & \textbf{0.1951} \\
\bottomrule
\end{tabular}
\end{table}

\subsection{Modality and Location Coverage}

On the held-out split, Dice was 0.1154 for CTA (11 cases) and 0.2021 for MRA (30 cases); the corresponding F1 values were 0.2417 and 0.3549. These measurements show higher performance on the MRA subset of this split, but the small and unequal subgroup sizes do not establish a general modality advantage. Only 25 of 52 location classes appeared in held-out ground truth, so the comparison primarily reflects locations represented in these 41 cases.

\section{Discussion}

On the internal held-out split, V-PVA scored higher than the tested direct and vessel-aware systems under their respective training protocols. The proposal ablation suggests that a predicted binary vessel map helps form cleaner lesion candidates while maintaining lesion-level coverage. Component-level verification then removes many false candidates without changing the voxel boundaries of those it retains. Anatomical assignment gives each retained mask a vessel-specific location, separating the decision about lesion extent from the decision about location identity. The validation error analysis makes this separation observable by distinguishing missed proposals, rejected lesions, and incorrect location assignments. Together, these findings support separating vessel-guided candidate formation, component-level filtering, and anatomical location assignment. Because V-PVA retains a lesion boundary alongside its vessel-specific label, its output can be presented as a reviewable overlay in clinician-facing image-analysis systems.

Several limitations define the scope of these findings. The 41-case internal held-out split contains only 25 of the 52 location classes and has unequal CTA and MRA subsets (11 and 30 cases); independent cohorts are needed to assess less-represented locations and modality-specific performance. The vessel parser was trained with organizer-generated silver masks, and missing or mislabeled predicted branches may affect proposal, verification, and assignment. Because verification and assignment preserve the proposal voxels, lesions missed or inaccurately delineated by proposal cannot be corrected downstream. Among the baselines, our same-split reimplementation of VesselAware-MTNet~\cite{taparsah2026} achieved the highest Dice and F1, but it did not reproduce the original model's ensemble or preprocessing; the reported comparison therefore applies to this reimplementation.

\section{Conclusion}

We presented V-PVA, a sequential framework that uses predicted vessel anatomy for aneurysm proposal, component verification, and vessel-specific location assignment. Verification accepts or rejects each proposed component, allowing retained lesions to receive an anatomical label without changing their proposed voxel boundaries. On an internal held-out TopAneu-26 split, V-PVA achieved higher vessel-specific Dice and F1 than the tested comparison models; validation ablations showed improved candidate quality with a predicted vessel map and fewer false candidates after verification. Together, these results illustrate how predicted vessel anatomy can support three distinct decisions---where to search, which candidates to retain, and how to label them---to produce vessel-specific aneurysm masks.

\section*{Acknowledgment}
This work was supported by IITP grants funded by MSIT (IITP-2023-RS-2023-00256081 and RS-2026-25549926) and the ANCHOR Program funded by MOE and the Seoul Metropolitan Government (2026-ANCHOR-01-110), Republic of Korea.

\bibliographystyle{IEEEtran}
\bibliography{references}

\end{document}